\documentclass[]{spie}  

\usepackage{amsmath,amsfonts,amssymb}
\usepackage[colorlinks=true,linkcolor=blue,citecolor=blue,urlcolor=blue]{hyperref}
\usepackage{booktabs}
\usepackage{graphicx}
\usepackage{xcolor}
\usepackage{listings}
\usepackage{tikz}
\usetikzlibrary{positioning, fit, backgrounds, calc, arrows.meta}

\definecolor{spienavy}{RGB}{31,78,121}
\definecolor{spiemid}{RGB}{46,117,182}
\definecolor{spiered}{RGB}{192,0,0}
\definecolor{spieamber}{RGB}{232,163,61}

\title{From Sky to Screen - Improving File Downlinking over Error-Prone, Omni-directional Links from the Stratosphere}

\author[a]{Emaad Paracha} 
\author[b]{Steven J. Benton} 
\author[b]{Aurelien A. Fraisse}
\author[c]{Ajay S. Gill} 
\author[d]{John W. Hartley}
\author[e]{Bradley Holder}
\author[b]{William C. Jones} 
\author[d]{Lun Li} 
\author[b]{Thuy Vy T. Luu}
\author[f,g]{Richard J. Massey} 
\author[h]{Jacqueline E. McCleary} 
\author[i]{Johanna M. Nagy} 
\author[j,a]{C. Barth Netterfield}
\author[k]{Susan F. Redmond} 
\author[k]{Jason D. Rhodes} 
\author[d]{L. Javier Romualdez}
\author[g]{J\"urgen Schmoll} 
\author[h]{Sayan Saha} 
\author[e,d]{Bryce J. J. Warren} 
\author[d]{Jason Brown}
\author[d]{Peter Bartosik}
\author[e,d]{Benjamin E. Boyd} 
\author[d]{Pablo Trujillo}
\author[m,b]{Philippe Voyer} 

\affil[a]{Department of Physics, University of Toronto, Toronto, ON, Canada}
\affil[b]{Department of Physics, Princeton University, Princeton, NJ, USA}
\affil[c]{NRC Herzberg Astronomy and Astrophysics Research Centre, Victoria, BC, Canada}
\affil[d]{StarSpec Technologies Inc., Ayr, ON, Canada}
\affil[e]{University of Toronto Institute for Aerospace Studies (UTIAS), Toronto, ON, Canada}
\affil[f]{Centre for Extragalactic Astronomy, Department of Physics, Durham University, Durham, UK}
\affil[g]{Institute for Computational Cosmology, Department of Physics, Durham University, Durham, UK}
\affil[h]{Department of Physics, Northeastern University, Boston, MA, USA}
\affil[i]{Department of Physics, Case Western Reserve University, Cleveland, OH, USA}
\affil[j]{David A. Dunlap Department of Astronomy and Astrophysics, University of Toronto, Toronto, ON, Canada}
\affil[k]{Jet Propulsion Laboratory, California Institute of Technology, Pasadena, CA, USA}
\affil[m]{Department of Mechanical and Aerospace Engineering, Princeton University, Princeton, NJ, USA}

\authorinfo{Send correspondence to Emaad Paracha: E-mail: emaad.paracha@mail.utoronto.ca}

\begin{document}
\maketitle

\begin{abstract}
Long-duration stratospheric balloon missions must transmit large volumes of scientific and telemetry data over variable, omni-directional links that are prone to packet loss and bandwidth fluctuations. To address this, we developed a semi-autonomous file-downlink system for high-altitude astronomy missions such as SuperBIT and its successor, GigaBIT. The system comprises a payload client, a ground server, and a cleaner program capable of operating across both UDP and TCP links. The client manages a dynamic queue of data products and divides them into fixed-size chunks with metadata, enabling resumable transfers and selective retransmissions. This chunk-level approach ensures that only corrupted or missing data is resent, reducing bandwidth usage. The system increases overall throughput and substantially improves telemetry downlink on the constrained links typical of stratospheric telescope missions. This paper presents the system design and protocol behaviour in detail, situates it within SuperBIT's broader communications architecture, reports its performance during SuperBIT's final flight, and introduces \emph{parachuter}, an open-source reimplementation released so that future missions can adopt and extend the approach.
\end{abstract}

\keywords{Scientific ballooning, stratospheric balloons, data downlink, telemetry, UDP, selective retransmission, SuperBIT, open-source software}

\section{INTRODUCTION}
\label{sec:intro}
Balloon-borne astronomy occupies a productive middle ground between ground-based and space-based observatories. Flying above ninety-nine percent of the atmosphere gives a stratospheric telescope access to near space-quality imaging at a fraction of the cost and risk of a satellite, while still allowing the payload to be recovered and reflown. The Super-pressure Balloon-borne Imaging Telescope (SuperBIT) is a 0.5\,m modified Dall-Kirkham telescope built for wide-field, diffraction-limited optical and near-ultraviolet imaging\cite{romualdez2018,gill2024}. Over its 2023 super-pressure flight it demonstrated stable, near-diffraction-limited pointing and delivered a large scientific dataset, including weak-gravitational-lensing measurements of dozens of galaxy clusters\cite{gill2024,mccleary2023,saha2026}. The scientific case for the platform, the sensitivity of stratospheric imaging to weak lensing in particular, has been developed across the collaboration's ``Lensing in the Blue'' series\cite{shaaban2022,mccleary2023,saha2026}.

The scientific value of such a mission is realised only once its data reaches the ground. A modern science detector produces large image files at a steady cadence, and a long flight accumulates thousands of them. The links available to a balloon, however, are nothing like a terrestrial network connection. They are slow, intermittent, shared with command and telemetry traffic, and in most operating modes effectively one-way. The full set of links SuperBIT carried, and the operational strategy for choosing among them, are described in our companion overview of SuperBIT's communications and observation strategy\cite{paracha2024}. A downlink strategy that assumes a reliable, bidirectional, acknowledged channel, as ordinary file-transfer tools do, simply does not survive contact with these conditions.

This paper describes the file-downlink system we built to move science and engineering data off SuperBIT, the design choices that let it tolerate heavy packet loss without wasting precious bandwidth, and its behaviour during SuperBIT's 2023 flight. Section~\ref{sec:problem} characterises the downlink problem and the link environment. Section~\ref{sec:design} presents the three-program architecture, the on-the-wire chunk format, the ground-side reassembly and recovery logic, and the operator controls. Section~\ref{sec:parachuter} introduces \emph{parachuter}, a clean, documented, open-source reimplementation of the same ideas, released so that other balloon and remote-sensing missions can reuse the approach rather than rebuilding it. Section~\ref{sec:performance} reports flight performance, and Sections~\ref{sec:future} and~\ref{sec:conclusion} discuss limitations and conclusions. The same downlink approach is part of the baseline plan for GigaBIT, SuperBIT's larger successor\cite{voyer2024}.

\section{THE DOWNLINK PROBLEM}
\label{sec:problem}

\subsection{Data volume}
SuperBIT's science camera is a 16-bit, 61-megapixel detector (a Sony IMX-455 sensor in a QHY600M camera) taking exposures on the order of five minutes each\cite{gill2024}. A single raw science image is approximately 120\,MB, which compresses losslessly to roughly 50\,MB. Over a multi-week flight the payload generates thousands of science frames, alongside calibration images (darks, flats, and biases), pointing and star-camera logs, housekeeping telemetry, and engineering data. The aggregate volume to be returned is far larger than any single link can carry in real time, so the downlink system must continuously make prioritised choices about what to send, and must never waste capacity re-sending data that already arrived intact. As a physical backstop, full-resolution data was also written to recoverable hard drives that were released by parachute and retrieved on the ground, an approach demonstrated and analysed separately;\cite{sirks2023} the file-downlink system described here is the in-flight, over-the-air complement to that physical recovery path.

\subsection{The links}
Before and alongside the introduction of Starlink, SuperBIT relied on a set of satellite and line-of-sight links, each with its own bandwidth, reliability, and protocol constraints\cite{paracha2024}. Their characteristics are summarised in Table~\ref{tab:links}. The numbers make the problem concrete: at an average of a few tens of kilobits per second, a single compressed science image takes hours to deliver, and the lowest-rate links cannot realistically deliver a full image at all.

\begin{table}[ht]
\caption{Communication links available to SuperBIT, with approximate sustained throughput and the time to deliver one compressed ($\sim$50\,MB) science image. Adapted from the SuperBIT communications overview\cite{paracha2024}.}
\label{tab:links}
\begin{center}
\begin{tabular}{l l l l}
\toprule
\textbf{Link} & \textbf{Protocols} & \textbf{Typical rate} & \textbf{Time for one image} \\
\midrule
Starlink               & TCP/UDP (rsync) & 1--100+\,Mbps & seconds to minutes \\
Iridium Pilot          & TCP and UDP & 30--80\,kbps (rated 128\,kbps) & $\sim$4 hours \\
TDRSS High Gain        & UDP & 100\,kbps--1\,Mbps (avg.\ $\sim$150\,kbps) & $\sim$1 hour \\
TDRSS Omni             & UDP & $\sim$6\,kbps & $\sim$14 hours \\
Iridium Short Burst    & UDP & 255-byte packets every 15\,min & impractical \\
\bottomrule
\end{tabular}
\end{center}
\end{table}

These links span two qualitatively different regimes. The high-bandwidth regime is Starlink, which on SuperBIT supported ordinary reliable transport and was driven with \texttt{rsync} for bulk file transfer; its implementation and performance are the subject of a companion paper\cite{paracha2024}. The constrained regime is everything else: the Iridium Pilot link, the two TDRSS links, and Iridium Short Burst Data. Two features of the constrained links shaped every design decision that follows. First, most of them are \emph{omni-directional} and lossy: packets are dropped routinely, can arrive out of order sometimes, and are occasionally corrupted in flight by the communication chain or by single-bit upsets. Second, the links are effectively \emph{unidirectional} for bulk data. The uplink budget is consumed by commanding and telemetry, so the ground cannot return a steady stream of TCP-style acknowledgements to the payload. Any reliable-delivery mechanism therefore has to be built on top of a fire-and-forget channel, with a separate, very low-rate path, the existing command uplink, for the ground to ask for specific missing pieces.

\subsection{Why ordinary file transfer fails}
Standard tools are the wrong fit here. A TCP-based transfer assumes a continuous, low-loss, bidirectional path; on a lossy one-way link it stalls in retransmission timeouts and head-of-line blocking, and it cannot proceed at all when the return path is unavailable. A naive UDP-based transfer is the opposite failure: it is happy to send packets to the ground, but a single lost packet anywhere in a 50\,MB file leaves a corrupt, unusable result on the ground with no built-in way to recover just the missing bytes. What a balloon needs sits between the two: the loss tolerance and statelessness of UDP, combined with a way to detect exactly which parts of a file are missing and to request only those parts back, all while a human operator can re-prioritise the queue at any moment as flight conditions, link availability, and scientific priorities change\cite{paracha2024}.

\section{SYSTEM DESIGN}
\label{sec:design}

\subsection{Overview}
\begin{figure}[ht]
  \centering
  \begin{tikzpicture}[
    font=\small,
    box/.style={draw=spienavy, thick, rounded corners=2pt, fill=white, align=center, inner xsep=6pt, inner ysep=5pt},
    ghost/.style={font=\scriptsize\itshape, text=black!55, align=center},
    >={Stealth[length=2.6mm]}
  ]
  \node[box] (queue) {File database + priority queue\\ \scriptsize prioritized, operator-controlled};
  \node[box, below=9mm of queue] (sender) {\textbf{File Sender}\\ \scriptsize chunks files, adds 12-byte headers,\\ \scriptsize streams at the link rate};
  \node[box, right=46mm of sender] (recv) {\textbf{File Receiver}\\ \scriptsize validates each chunk and\\ \scriptsize writes it at its offset};
  \node[box, above=9mm of recv] (dot) {\textbf{Dotfile}\\ \scriptsize \texttt{x x . x} $\rightarrow$ \texttt{. . . .}};
  \node[box, right=7mm of dot] (clean) {\textbf{File Cleaner}\\ \scriptsize scans for gaps, reconciles\\ \scriptsize sent vs.\ received};
  \node[box, right=7mm of recv] (done) {\textbf{Completed files}\\ \scriptsize renamed and stored};
  \begin{scope}[on background layer]
    \node[draw=spienavy, rounded corners=4pt, fill=spienavy!5, inner sep=7pt, fit=(queue)(sender), label={[anchor=south west, font=\footnotesize\bfseries, text=spienavy]north west:PAYLOAD}] (ppanel) {};
    \node[draw=spienavy, rounded corners=4pt, fill=spienavy!5, inner sep=7pt, fit=(recv)(dot)(clean)(done), label={[anchor=south west, font=\footnotesize\bfseries, text=spienavy]north west:GROUND STATION}] (gpanel) {};
  \end{scope}
  \draw[->, thick, spienavy] (queue) -- (sender);
  \draw[->, line width=1.5pt, spienavy] (sender) -- node[above=0.5mm, font=\scriptsize\bfseries, text=spienavy, align=center]{Type 1 data + Type 2\\ file-name chunks} node[below=0.5mm, ghost]{lossy, one-way UDP link} (recv);
  \node[text=spiered, font=\footnotesize\bfseries] at ($(sender.east)!0.3!(recv.west)$) {$\times$};
  \draw[->, thick, spienavy] (recv) -- node[right=0.5mm, ghost]{every chunk\\ logged} (dot);
  \draw[->, thick, spienavy] (dot) -- (clean);
  \draw[->, thick, spienavy] (recv) -- (done);
  \draw[->, dashed, thick, spiered] (clean.east) -- ++(8mm,0) |- ($(sender.south)+(0,-12mm)$) node[pos=0.78, above=3.4mm, ghost, text=spiered]{Type 3: only the requested chunks are resent} node[pos=0.78, above=0.4mm, ghost, text=spiered]{retransmission requests (missing chunk IDs) over the low-rate command uplink} -- (sender.south);
  \end{tikzpicture}
  \caption{System architecture. The payload sender chunks queued files and sends Type 1 data and Type 2 file-name packets over a lossy, one-way UDP link. The ground receiver validates each chunk, writes it at its offset, and logs its arrival in a dotfile. The cleaner scans the dotfiles for gaps and requests only the missing chunk IDs over the low-rate command uplink, which the sender answers with Type 3 retransmit packets.}
  \label{fig:arch}
\end{figure}
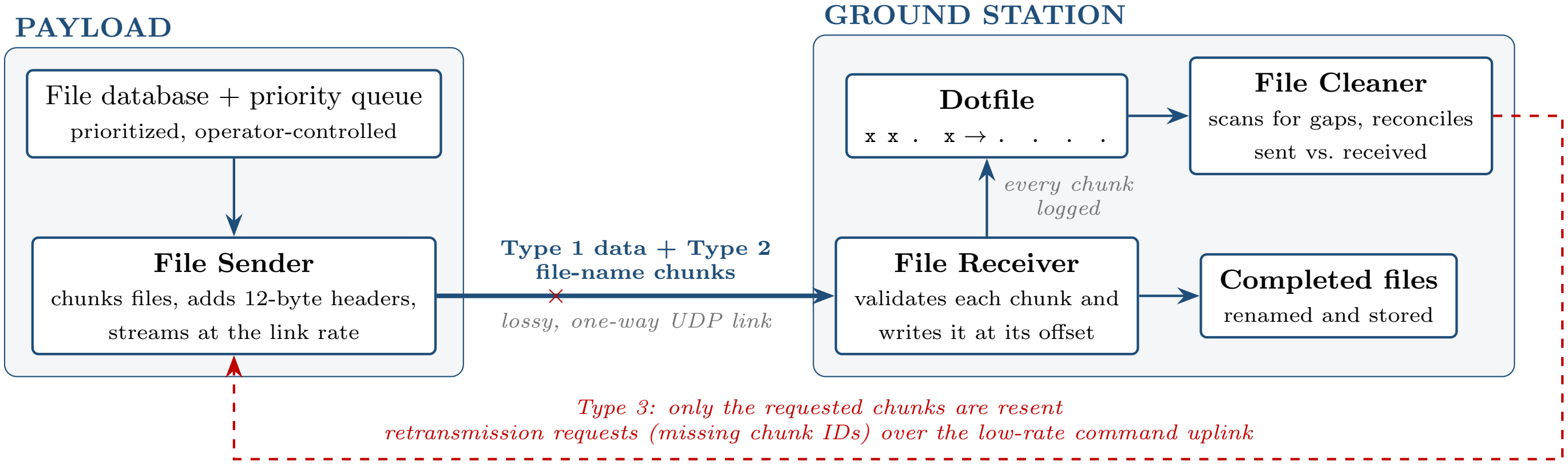

The downlink system is built from three cooperating programs. A \textbf{sender} (the client) runs on the payload flight computer. It maintains a database of files to be transmitted, breaks each file into fixed-size chunks, attaches a small metadata header to every chunk, and sends the chunks over the active link. A \textbf{receiver} (the server) runs at the ground station, validates each chunk as it arrives, writes it directly to disk at the correct offset, and tracks which chunks of each file are still missing. A \textbf{cleaner} also runs at the ground station; it inspects the partially-received files, works out exactly which chunks are absent, and issues low-rate retransmission requests back to the payload for only those chunks. Figure~\ref{fig:arch} sketches the data flow.

This split mirrors the asymmetry of the link. The payload pushes data outward continuously and statelessly; the intelligence about what has and has not arrived lives entirely on the ground, where the receiver actually sees the bytes. The only information that has to travel back up to the payload is a compact list of missing chunk ranges, which fits comfortably within the narrow uplink. Because the payload never blocks waiting for an acknowledgement, the sender can keep the link saturated at all times, which is exactly the behaviour wanted on an expensive, intermittently-available channel.

\subsection{Chunking and the packet format}
Every file is divided into fixed-size chunks. In the flight implementation each chunk is at most 16{,}192 bytes: a 12-byte header followed by up to 16{,}180 bytes of file data. A file of $S$ bytes is divided into $\lceil S / 16180 \rceil$ chunks, numbered from zero, with only the final chunk allowed to be short. Keeping each chunk small enough to fit inside a single datagram means that the loss, corruption, or reordering of one chunk is independent of every other chunk, which is exactly the property that makes selective retransmission possible. The chunk size is also a tune-able parameter: smaller chunks reduce the cost of any single loss but add header overhead, while larger chunks improve efficiency on clean links.

The flight protocol uses three header types, each 12 bytes long, distinguished by the values placed in the header fields:

\begin{itemize}
  \item \textbf{Type 1 (regular data):} \texttt{file\_id (i32)} $|$ \texttt{num\_chunks (u32)} $|$ \texttt{chunk\_id (u32)}, followed by the chunk's file bytes. This is the normal first-pass transmission of a chunk.
  \item \textbf{Type 2 (file name):} \texttt{file\_id (i32)} $|$ \texttt{0 (u32)} $|$ \texttt{0 (u32)}, followed by the file name as a string. The two zero fields act as a delimiter that marks the packet as a name record rather than data. This packet tells the ground what the assembled file should be called and signals the end of a file's transmission.
  \item \textbf{Type 3 (retransmit):} \texttt{file\_id (i32)} $|$ \texttt{0xffffffff (u32)} $|$ \texttt{chunk\_id (u32)}, followed by the chunk's file bytes. The all-ones delimiter marks the packet as a resend so the ground can distinguish recovered chunks from first-pass data and avoid resetting its bookkeeping for that file.
\end{itemize}

\begin{figure}[ht]
  \centering
  \begin{tikzpicture}[
    font=\small, >={Stealth[length=2.4mm]},
    cell/.style={draw=white, very thick, fill=spiemid, text=white, align=center, inner sep=1pt, minimum height=8.5mm, font=\scriptsize},
    datacell/.style={cell, fill=spienavy!8, text=spienavy},
    zerocell/.style={cell, fill=spiemid!40, text=black!70},
    delimcell/.style={cell, fill=spieamber, text=black!80},
    pill/.style={fill=spienavy, text=white, rounded corners=2pt, align=center, minimum height=8.5mm, font=\scriptsize},
    ghost/.style={font=\scriptsize\itshape, text=black!55}
  ]
  \node[pill, minimum width=40mm, minimum height=8mm] (file) at (5.05, 3.6) {\textbf{Science image (.FITS)}};
  \draw[->, line width=1.4pt, spiemid] (file.south) -- ++(0,-0.5);
  \foreach \i in {1,...,6} {
    \node[draw=spiemid, thick, fill=spienavy!5, rounded corners=1.5pt, minimum width=12mm, minimum height=7mm, font=\scriptsize, text=spienavy] at (\i*1.4-0.7, 2.15) {Chunk \i};
  }
  \node[text=spienavy] at (9.15, 2.15) {\dots};
  \node[ghost] at (5.05, 1.45) {16,192 bytes per chunk \; = \; 12-byte header + 16,180 bytes of data};

  \node[pill, minimum width=17mm] (p1) at (0.85, 0.5) {\textbf{Type 1}\\ Data};
  \node[cell, minimum width=15mm, anchor=west] (a1) at ($(p1.east)+(0.4,0)$) {File ID\\ (i32)};
  \node[cell, minimum width=18mm, anchor=west] (a2) at (a1.east) {Total chunks\\ (u32)};
  \node[cell, minimum width=15mm, anchor=west] (a3) at (a2.east) {Chunk ID\\ (u32)};
  \node[datacell, minimum width=33mm, anchor=west] (a4) at (a3.east) {Data (16,180 bytes)};
  \node[ghost, anchor=north west] at ($(a1.west)+(0,-0.55)$) {First-pass transmission of every chunk};

  \node[pill, minimum width=17mm] (p2) at (0.85, -1.6) {\textbf{Type 2}\\ File name};
  \node[cell, minimum width=15mm, anchor=west] (b1) at ($(p2.east)+(0.4,0)$) {File ID\\ (i32)};
  \node[zerocell, minimum width=18mm, anchor=west] (b2) at (b1.east) {0\\ (u32)};
  \node[zerocell, minimum width=15mm, anchor=west] (b3) at (b2.east) {0\\ (u32)};
  \node[datacell, minimum width=33mm, anchor=west] (b4) at (b3.east) {File name};
  \node[ghost, anchor=north west] at ($(b1.west)+(0,-0.55)$) {Sent last: names the file and marks the end of a transfer};

  \node[pill, minimum width=17mm] (p3) at (0.85, -3.7) {\textbf{Type 3}\\ Retransmit};
  \node[cell, minimum width=15mm, anchor=west] (c1) at ($(p3.east)+(0.4,0)$) {File ID\\ (i32)};
  \node[delimcell, minimum width=18mm, anchor=west] (c2) at (c1.east) {Delimiter\\ ($2^{32}-1$)};
  \node[cell, minimum width=15mm, anchor=west] (c3) at (c2.east) {Chunk ID\\ (u32)};
  \node[datacell, minimum width=33mm, anchor=west] (c4) at (c3.east) {Data (16,180 bytes)};
  \node[ghost, anchor=north west] at ($(c1.west)+(0,-0.55)$) {Fills gaps: only chunks the ground reports missing are resent};
  \end{tikzpicture}
  \caption{Chunking and the three 12-byte packet headers. Every file is divided into fixed-size chunks; the header carried by each packet lets the ground place any chunk at its correct offset, identify file-name records, and distinguish retransmissions from first-pass data.}
  \label{fig:chunks}
\end{figure}
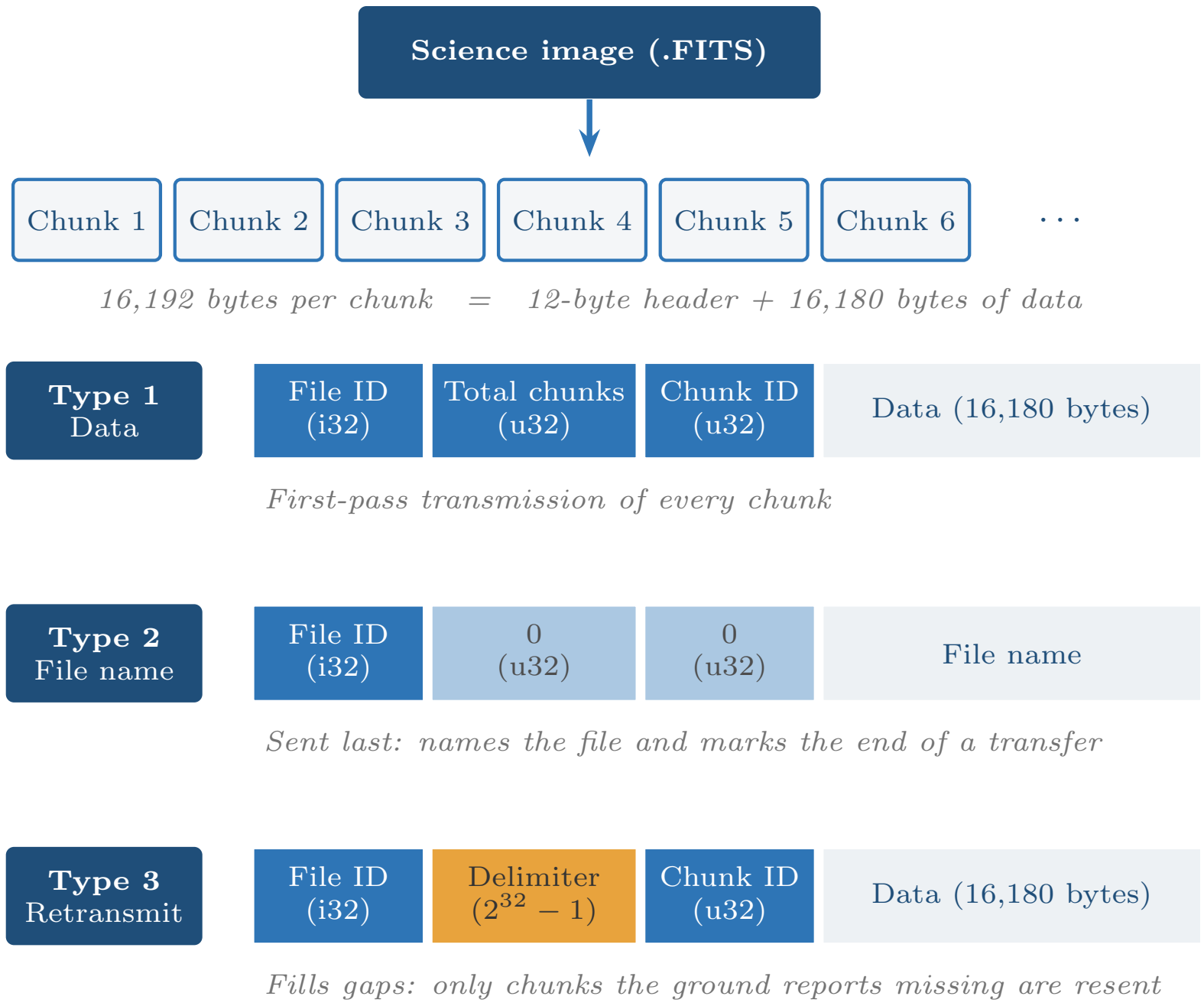

Figure~\ref{fig:chunks} summarises the chunking scheme and the three header layouts.

Because the chunk identifier and the total chunk count travel in every data packet, the receiver can place any chunk at its correct byte offset, $\texttt{chunk\_id} \times 16180$, in the output file the instant it arrives, with no dependence on arrival order and no need to buffer the whole file in memory. This is essential on resource-constrained flight hardware where a single science image is already a significant fraction of available RAM. It also means the system is naturally resumable: a transfer interrupted by a link outage simply continues from wherever it left off, because the ground already knows which offsets it has filled.

\subsection{Ground-side reassembly and the dotfile}
When the first chunk of a new file arrives, the receiver creates two files on disk: the data file itself, written to at the correct offsets as chunks come in, and a companion \emph{dotfile} that records the receipt state of every chunk. The dotfile begins as a string of \texttt{x} characters, one per expected chunk; each \texttt{x} is converted to a \texttt{.} as the corresponding chunk is received and committed. The file name packet (Type 2) arrives last and is appended to the end of the dotfile after a delimiter, so the dotfile also carries the eventual output name.

\begin{figure}[ht]
  \centering
  \includegraphics[width=0.95\textwidth]{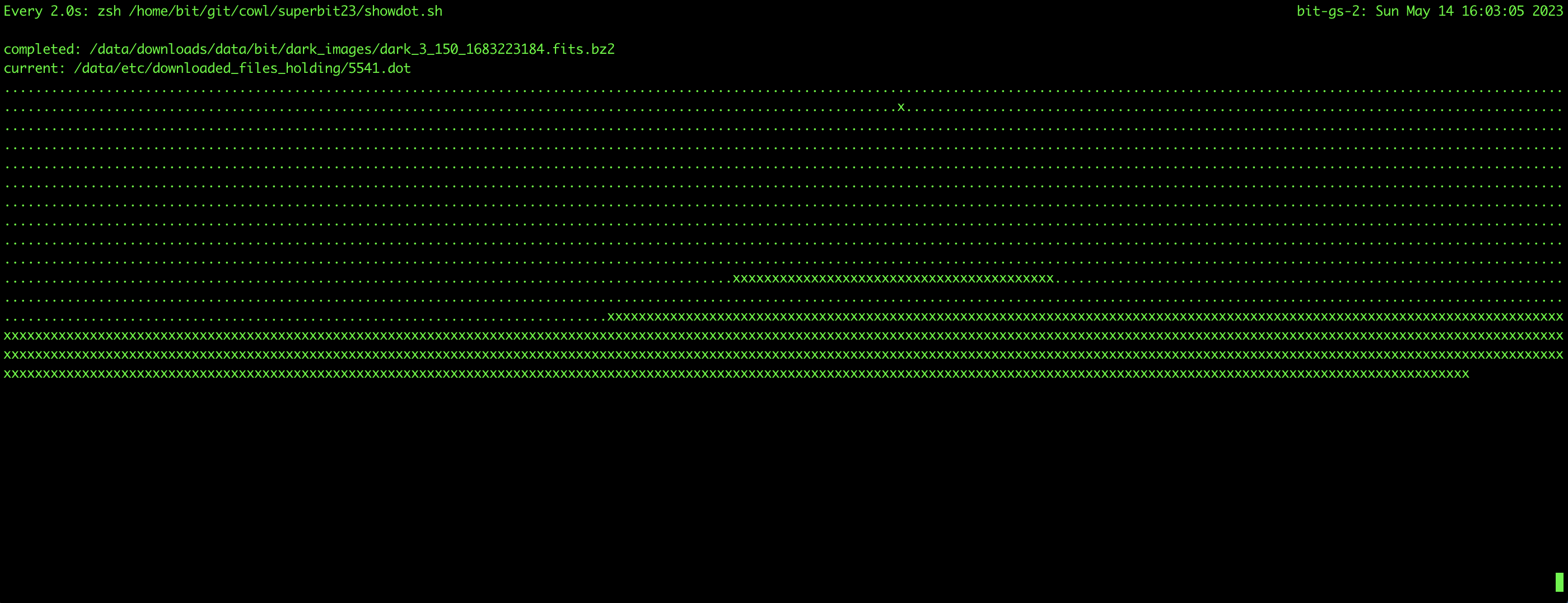}
  \caption{A live dotfile monitor during the 2023 flight. Received chunks appear as dots and chunks still missing as \texttt{x} characters; the header lines show the file most recently completed and the dotfile currently being filled.}
  \label{fig:dotfile}
\end{figure}

Figure~\ref{fig:dotfile} shows a live dotfile monitor from the 2023 flight.

The dotfile is the heart of the recovery mechanism. At any moment it is a complete, human-readable map of which chunks of a file are present and which are still missing: a run of dots is a contiguous received region, and a run of \texttt{x}s is a gap. When every chunk has been received and the file name is known, the receiver renames the data file to its final name and moves it into the completed-files directory. If some chunks are still missing, the dotfile shows exactly which ones, and that map is what the cleaner consumes. Because the state lives in a plain file on disk rather than in process memory, a receiver restart loses nothing: it picks up every in-progress assembly exactly where it was.

\subsection{The cleaner and selective retransmission}
The cleaner runs on the ground alongside the receiver and can operate automatically or under manual control. On each pass it scans the dotfiles for gaps, computes the missing chunk ranges, and sends commands up to the payload requesting retransmission of precisely those chunks. The payload answers with Type 3 retransmit packets, which the receiver slots into the existing data file and dotfile without creating new ones. Crucially, only the missing bytes are ever resent; a file that arrives 99\% intact costs only the missing 1\% to complete, rather than a full resend.

The cleaner also performs a higher-level reconciliation. It can request a copy of the payload's list of files marked as ``sent,'' cross-reference that list against what has actually been received and completed on the ground, and request retransmission of whole files that never arrived at all, for example because the payload was transmitting during a link outage. This two-level design, chunk-level gap filling plus file-level reconciliation, means a file is not considered done until the ground has independently confirmed it is complete and correct. The combination guards against both kinds of loss: the small, frequent gaps within a file, and the rarer case of an entire file missed.

\subsection{Payload database, prioritisation, and operator control}
The payload maintains a database (a PostgreSQL instance in the flight system) of every file registered for downlink, recording its identifier, name, size, and chunking, and serves files from a prioritised queue drawn from a set of watched directories (for example, science, dark, and flat directories scanned in priority order). Operators can re-order that queue in flight, interrupt the current transfer to push a high-priority file to the front, request specific chunk ranges, resend a file's name, or switch the active link. Because flight conditions, link availability, and scientific priorities all change over the course of a long flight, this live control is necessary for optimal flight and data monitoring. The same commanding and telemetry infrastructure that carries these controls is shared with the rest of the payload\cite{paracha2024}, so the downlink system imposes only a light, low-rate load on the uplink.

\section{THE \lowercase{parachuter} OPEN-SOURCE RELEASE}
\label{sec:parachuter}
The flight software described above was written under flight-schedule pressure and is tightly coupled to SuperBIT's specific commanding, telemetry, and database infrastructure. To make the approach reusable, we have reimplemented it as a clean, self-contained, documented open-source project called \emph{parachuter}, written in Rust and available on GitHub\cite{parachuter}. The intent is that a future mission, balloon-borne or otherwise, can adopt a tested file-downlink stack rather than rebuilding one. The remainder of this section describes how \emph{parachuter} hardens each part of the flight design.

\subsection{Single binary, multiple modes}
The whole project is one binary with \texttt{sender}, \texttt{receiver}, \texttt{cleaner}, \texttt{ctl}, and \texttt{monitor} subcommands. A ground deployment runs the receiver and cleaner as two services; a flight deployment runs the sender. Each mode is its own process, so a fault in one cannot take down another, and each can have its own restart policy and resource limits. A live terminal monitor also prints a table of in-progress reassemblies and their completion fractions.

\subsection{A hardened wire protocol}
Each datagram carries a fixed 32-byte header followed by a variable payload. The header layout is summarised in Table~\ref{tab:wire}. Relative to the 12-byte flight header, the additions are a magic prefix (\texttt{PARC}) that rejects stray traffic landing on the receive port, an explicit version byte that gives a clean upgrade path, an explicit packet-type enumeration rather than overloaded sentinel values, a payload-length field, and a CRC32 computed over the entire datagram with the CRC field zeroed. The CRC catches the single-bit corruption that communication links and cosmic-ray upsets introduce, corruption that the flight protocol could not detect at the packet level. Receivers are required to drop unknown packet types without crashing, ensuring the downlinking continues unperturbed.

\begin{table}[ht]
\caption{The 32-byte \emph{parachuter} datagram header. All multi-byte integers are little-endian.}
\label{tab:wire}
\begin{center}
\begin{tabular}{l l l}
\toprule
\textbf{Offset} & \textbf{Size} & \textbf{Field} \\
\midrule
0  & 4 & magic = \texttt{PARC} \\
4  & 1 & version \\
5  & 1 & packet type (Data, Manifest, Retransmit, NameOnly, Heartbeat) \\
6  & 2 & flags (e.g.\ LAST\_CHUNK, COMPRESSED, RETRANSMIT\_HINT) \\
8  & 8 & file\_id (i64) \\
16 & 4 & chunk\_id (u32) \\
20 & 4 & num\_chunks (u32) \\
24 & 4 & payload\_len (u32) \\
28 & 4 & crc32 (over header + payload, crc field zeroed) \\
32 & \dots & payload \\
\bottomrule
\end{tabular}
\end{center}
\end{table}

\subsection{A durable manifest sidecar}
The dotfile concept is replaced by a compact binary manifest stored alongside the data file, holding a packed bitmap with one bit per chunk. A 600\,MB file at 16\,kB chunks needs only about 5\,kB of bitmap, versus tens of kilobytes for one character per chunk. The sidecar has its own magic prefix and version, stores the chunk payload size, the chunk count, the file size (set authoritatively when the last chunk arrives), and the file name, and is updated atomically by rename, so a power failure mid-write always leaves either the old or the new state, never a partial one. The reassembler tolerates arbitrary out-of-order delivery, manifest-first and data-first arrival, duplicate chunks, single-chunk and empty files, and exact-multiple file sizes.

\subsection{Ledger, rate limiter, and named links}
The payload tracks every registered file in a SQLite ledger in write-ahead-logging mode, so a status dashboard can read it without blocking the sender's writes, and the whole ledger is a single portable file with no separate database server to deploy. Throughput is capped by a token-bucket rate limiter that smooths over brief stalls and supports very low rates (for example 30\,kbit/s on TDRSS) without arbitrary clamps. Links are declared by name in a TOML configuration file, each with a destination address, port, and rate cap; an operator can switch the active link, change the chunk size, or retune the rate at runtime over a Unix-domain control socket, without restarting any process. Multicast links are joined automatically by the receiver, so switching from a unicast pilot link to a multicast relay needs no change on the ground.

\subsection{Layered retransmission deduplication and testing}
The cleaner uses three independent mechanisms to avoid flooding the link: it subtracts ranges already present in the sender's live queue, it suppresses any range it requested within a configurable time-to-live, and it enforces a per-link budget on how many requests it issues per pass and how closely spaced they may be. The project ships with a configuration reference, a design document describing the wire and sidecar formats, and a self-contained test suite covering out-of-order delivery, manifest-first and data-first arrival, duplicate detection, missing-range computation, and CRC-based corruption detection, none of which requires real network sockets or running daemons. By releasing it openly we hope to lower the barrier for the next mission that faces the same constrained-downlink problem, and we welcome reuse and citation\cite{parachuter}.

\section{PERFORMANCE ON SUPERBIT'S FINAL FLIGHT}
\label{sec:performance}
SuperBIT launched from Wanaka, New Zealand on 16 April 2023 and flew for 45 nights, returning a large science dataset that has since supported weak-lensing shape catalogs of dozens of merging galaxy clusters\cite{gill2024,saha2026}. The file-downlink system was the mechanism by which a large fraction of the over-the-air data, and effectively all of the lower-rate engineering and telemetry data, reached the ground, complementing the full-resolution datasets recovered physically from parachute-dropped drives\cite{sirks2023} and the physical recovery of the payload.

The practical effect of chunk-level selective retransmission is best stated as bandwidth saved. On a lossy link, a whole-file resend strategy pays the full size of a file every time any part of it is lost; the chunked approach pays only for the bytes actually missing. Over a flight with many partially-received files, this difference compounds into a large reduction in total bytes transmitted and a correspondingly large reduction in the time needed to complete the dataset.

From 4 May 2023, following the failure of the high-bandwidth Starlink link, until the end of the flight roughly three weeks later, the file-downlink system delivered 2{,}388 files totalling 93.3\,GB, primarily over TDRSS. Sustained around the clock, this corresponds to an effective throughput of approximately 0.41\,Mbps, or about 4.4\,GB per day, a figure that is inclusive of link dropouts, handover gaps, and pass cancellations, and that sits well within the 100\,kbps to 1\,Mbps envelope of the TDRSS High Gain link it predominantly used.

Table~\ref{tab:results} summarises the campaign.

\begin{table}[ht]
\caption{File-downlink system performance from 4 May 2023 to the end of the flight, primarily over TDRSS.}
\label{tab:results}
\begin{center}
\begin{tabular}{l l}
\toprule
\textbf{Quantity} & \textbf{Value} \\
\midrule
Files delivered & 2{,}388 \\
Volume delivered & 93.3\,GB ($\sim$4.4\,GB per day) \\
Effective around-the-clock throughput & $\sim$0.41\,Mbps, dropouts included \\
Files arriving with missing chunks & 822 (34\%) \\
Data chunks retransmitted & 214{,}041 (3.47\,GB, 3.7\% of volume) \\
Retransmission requests & 21{,}958 (55\% single-chunk, 45\% multi-chunk) \\
Whole-file resend cost for the same losses & $\sim$36.4\,GB \\
Volume saved by chunk-level recovery & $\sim$33\,GB (90\% less retransmitted data) \\
Link time saved & $\sim$178 hours $\approx$ 1 week (35\% of the campaign) \\
\bottomrule
\end{tabular}
\end{center}
\end{table}

Of those files, 822 (34\%) arrived with at least one chunk missing. Recovering them required retransmitting 214{,}041 data chunks (plus 634 file-name records), amounting to 3.47\,GB, only 3.7\% of the delivered volume and consistent with an overall chunk-loss rate of roughly 3.7\%. The cleaner issued 21{,}958 retransmission requests: 55\% were for single chunks lost to intermittent dropouts and 45\% covered longer outages, with an average of 260 chunks (4.2\,MB, under a tenth of a compressed science image) resent per affected file. Under a whole-file resend policy, the same losses would have cost roughly 36.4\,GB at the mean compressed-image size of 44.29\,MB, and in practice more, since about a third of those resent files would themselves have arrived with new losses. Chunk-level recovery therefore reduced retransmitted volume by over 90\%, saving on the order of 33\,GB. At the observed effective rate this is equivalent to approximately 178 hours, roughly one week, of link time recovered out of the three-week post-Starlink campaign: a 35\% saving.

Beyond the raw numbers, the system met its operational goal: science images that arrived with a handful of lost chunks were quietly completed by the cleaner in the background rather than being abandoned, and operators retained continuous control over what was prioritised as conditions changed. The same design now underpins planning for GigaBIT, SuperBIT's larger successor, where data volumes will be higher still and an efficient, loss-tolerant downlink will matter even more\cite{voyer2024}.

\section{LIMITATIONS AND FUTURE WORK}
\label{sec:future}
The approach has known limitations, several of which are natural next steps. The data channel is purely one-way, so completion can only be confirmed by the ground inspecting what it has received; there is no end-to-end acknowledgement from receiver to sender beyond the cleaner's request path. Only one link is active at a time, so switching links on failure is currently an operator action rather than an automatic failover based on delivery rate or last-completion age. If the very last chunk of a multi-chunk file arrives before any other chunk, the reassembler currently defers it until an earlier chunk establishes the chunk geometry, and the sender retransmits it later; a small in-memory hold buffer would remove this case. Packets are unauthenticated, which is acceptable on a trusted ground link but would warrant a tunnel on an untrusted network. Finally, observability today is limited to control-socket status and periodic ledger snapshots; a structured metrics endpoint is a natural addition. The open-source \emph{parachuter} project is the vehicle through which we intend to address these, and we encourage external contributions\cite{parachuter}. There may be more changes to \emph{parachuter} after the publication of this manuscript, and users and contributers are invited to view the project on GitHub for the latest updates\cite{parachuter}. 

\section{CONCLUSION}
\label{sec:conclusion}
Returning large science datasets from a stratospheric balloon is fundamentally a problem of moving bytes reliably over links that are narrow, lossy, and effectively one-way. We have shown that a chunk-based downlink system, in which the payload statelessly ships small, self-describing chunks and the ground independently tracks and requests only what is missing, meets this challenge while wasting almost no bandwidth on redundant resends. The system proved itself across SuperBIT's final flight, operating alongside the mission's higher-bandwidth Starlink link and its physical parachute-drive recovery\cite{paracha2024,sirks2023}, and its code is now available to the wider community as the open-source \emph{parachuter} project, ready for adoption and extension by future balloon-borne and remote-sensing missions, including GigaBIT\cite{voyer2024,parachuter}.

\acknowledgments
The SuperBIT 2023 science flight could only have been possible with the contribution of many people. The SuperBIT preflight integration campaign took place at the NASA Columbia Scientific Balloon Facility (CSBF) under contract from NASA's Balloon Program Office (BPO). The launch from the Wanaka airport in New Zealand was provided by NASA, and support during the Wanaka campaign was provided by NASA CSBF personnel. The US team acknowledges support from the NASA APRA grant 80NSSC22K0365. Canadian team members acknowledge support from the Canadian Institute for Advanced Research (CIFAR), the Natural Science and Engineering Research Council (NSERC), and the Canadian Space Agency (CSA). A portion of this research was carried out at the Jet Propulsion Laboratory, California Institute of Technology, under a contract with the National Aeronautics and Space Administration (80NM0018D0004). British team members acknowledge support from the Royal Society (grant RGF/EA/180026), the UK Science and Technology Facilities Council (grant ST/V005766/1), and Durham University's astronomy survey fund. The Dunlap Institute is funded through an endowment established by the David Dunlap family and the University of Toronto. Portions of this manuscript were prepared with the aid of generative AI tools; all work, data, and analysis presented are original and the authors’ own. After using this tool/service, the author(s) reviewed and edited the content as needed and take(s) full responsibility for the content of the publication.


\end{document}